\documentclass[sigconf, screen]{acmart} 
\usepackage[ruled,linesnumbered]{algorithm2e} 
\usepackage{graphicx} 
\usepackage{subcaption} 
\usepackage{mathtools} 
\usepackage{xcolor}

\AtEndPreamble{
	\theoremstyle{acmdefinition}
	\newtheorem{prule}[theorem]{Rule}
}

\setcopyright{none}
\copyrightyear{2026}
\acmYear{2026}
\acmDOI{} 
\acmConference[]{}{}{}
\acmISBN{}

\begin{document}
\title{PDCC: Deterministic Concurrency Control Without Prior Knowledge of Transaction Read-Write Sets}

\author{Denglong Li}
\additionalaffiliation{%
	\institution{Beijing Academy of Blockchain and Edge Computing}
	\city{Beijing}
	\country{China}
}

\affiliation{
	\institution{Tsinghua University}
	\city{Beijing}
	\country{China}
}
\email{li-dl24@mails.tsinghua.edu.cn}

\author{Gerui Wang}
\affiliation{
	\institution{Beijing Academy of Blockchain and Edge Computing}
	\city{Beijing}
	\country{China}
}
\email{wanggerui@baec.org.cn}

\author{Tian Guan}
\authornote{Co-corresponding authors.}
\affiliation{
	\institution{Tsinghua Shenzhen International Graduate School, Tsinghua University}
	\city{Shenzhen}
	\country{China}
}
\email{guantian@sz.tsinghua.edu.cn}

\author{Mingchao Wan}
\authornotemark[2]
\affiliation{
	\institution{Beijing Academy of Blockchain and Edge Computing}
	\city{Beijing}
	\country{China}
}
\email{chainmaker@baec.org.cn}

\renewcommand{\shortauthors}{Denglong Li et al.}
\begin{abstract}
	Achieving high throughput in modern transaction processing systems requires efficient parallel execution while maintaining strict state consistency. However, traditional non-deterministic concurrency control protocols introduce serial dependencies between the primary node and replica nodes, whereas existing deterministic protocols struggle with the inherent uncertainty of transaction read-write sets or suffer from excessive aborts under high contention.
	In this paper, we propose PDCC, a deterministic concurrency control protocol that does not require \textit{a priori} knowledge of transaction read-write sets. 
	By incorporating \emph{Read-After-Write (RAW)-based conflict detection}, \emph{lightweight re-validation}, \emph{Write-After-Write (WAW) conflict resolution}, and \emph{dynamic batching}, PDCC achieves efficient parallel processing while preserving serializability and determinism.
	PDCC belongs to the same category of concurrency control protocols as Aria, the state-of-the-art protocol, but achieves higher transaction throughput.
	We integrate PDCC into ChainMaker and evaluate its performance on YCSB and SmallBank benchmarks  \footnote{Our code is available at \url{https://anonymous.4open.science/r/PDCC/}}.
	Experimental results show that PDCC achieves up to 14.4$\times$ higher throughput than Aria and up to 4.2$\times$ higher throughput than the ChainMaker execution layer.
	By combining deterministic execution with efficient parallelism and eliminating the need for \textit{a priori} read-write set knowledge, PDCC provides a practical solution for high-performance transaction processing systems.
\end{abstract}



\maketitle

\section{Introduction}
\label{Introduction}
High throughput is critical for modern transaction processing systems, prompting a shift from serial execution to parallel transaction processing. These parallel processing techniques can be classified along two key dimensions: knowledge of transaction read-write sets and execution determinism. 

The first dimension concerns whether transaction read-write sets must be known \textit{a priori}.
Static analysis-based methods \cite{Calvin,BOHM,PWV,QStore,Caracal} require pre-acquired read-write sets to schedule execution paths, whereas dynamic concurrency control methods \cite{LiTM,DOCC,aria,blockstm,Spectrum} detect conflicts at runtime.
In blockchain systems, the quasi-Turing completeness \cite{EthereumYellowPaper} of smart contracts introduces dynamic control flows (e.g., conditional branches and cross-contract calls), making read-write sets highly runtime-dependent and difficult to predict accurately before execution.
Dynamic concurrency control overcomes this fundamental challenge by capturing real-time conflicts during execution without requiring any \textit{a priori} knowledge, making it far more practical for blockchain systems.

\begin{figure}[t]
	\centering
	\includegraphics[width=0.99\linewidth]{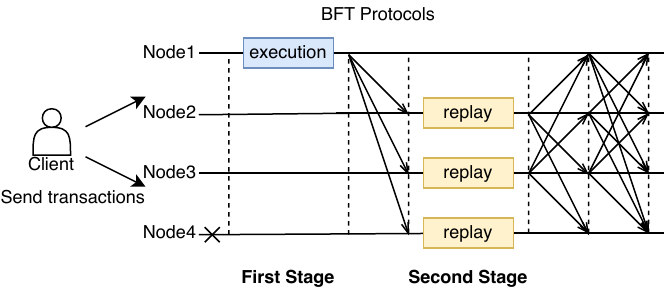}
	\caption{Two-stage execution architecture}
	\label{fig:twostage}
\end{figure}

\begin{figure}[t]
	\centering
	\includegraphics[width=0.99\linewidth]{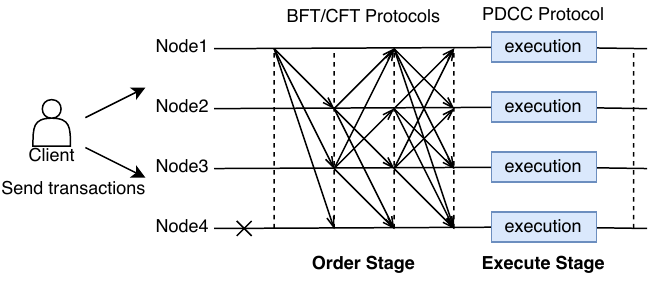}
	\caption{Order-Execute (OE) architecture}
	\label{fig:OE}
\end{figure}

The second dimension concerns execution determinism, categorizing protocols into non-deterministic \cite{OCC,silo,Polaris,TicToc,Hekaton,Cicada} and deterministic concurrency control \cite{Calvin,BOHM,Caracal,aria,blockstm,Spectrum}. 
Under identical initial world states and transaction inputs, deterministic concurrency control guarantees identical serializable final states across nodes, whereas non-deterministic control may result in divergent serializable final states.
Due to this divergence, blockchain systems using non-deterministic protocols must adopt a \emph{two-stage execution architecture} \cite{Eve,Dickerson,OptSmart,Dipetrans,partdag} to maintain state consistency (Figure~\ref{fig:twostage}). 
In the first stage, the primary node executes transactions in parallel, determines a serializable order, and generates scheduling metadata.
In the second stage, replica nodes replay transactions following this metadata to reproduce the same serializable outcome as the primary node.
Although this guarantees consistency, it introduces a strict inter-node serial dependency, as replicas remain idle until the primary completes execution and disseminates metadata.
ChainMaker, a leading industrial consortium blockchain in China \cite{BeijingGov2026ChainMaker}, adopts this architecture with an OCC-based \cite{OCC} non-deterministic concurrency control protocol \cite{chainmaker}, making it a representative system for evaluating the performance implications of this design.
Conversely, deterministic protocols naturally fit the prevalent \emph{Order-Execute (OE)} architecture \cite{QuorumGighub,FISCO-BCOS,HighthroughputByzantinefaulttolerance} (Figure~\ref{fig:OE}). 
Once a global transaction sequence is established in the Order stage via consensus, all nodes in the Execute stage execute transactions independently using deterministic concurrency control to reach identical serializable outcomes in a single stage. 
This eliminates primary-replica dependencies and scheduling metadata generation overheads inherent in the two-stage execution architecture.

At the intersection of these two dimensions, the state-of-the-art protocol Aria \cite{aria} stands out by requiring zero \textit{a priori} knowledge while providing deterministic concurrency control, making it naturally compatible with the OE architecture.
However, Aria suffers from severe performance degradation under high workload contention due to its restriction on Write-After-Write (WAW) conflicts, particularly as the write ratio increases, which severely limits the effectiveness of its deterministic reordering mechanism.

To overcome these limitations, we propose PDCC, a practical deterministic concurrency control protocol requiring zero \textit{a priori} knowledge. Specifically, PDCC incorporates four key mechanisms: (1)~\emph{Read-After-Write (RAW)-based conflict detection}, (2)~\emph{lightweight re-validation}, (3)~\emph{WAW conflict resolution}, and (4)~\emph{dynamic batching}. 
This combination achieves efficient parallel execution while strictly preserving both serializability and determinism.
PDCC differs from Aria in several key aspects.
First, PDCC tracks the transaction indices of all writers for each key, rather than only the minimum writer index as in Aria, allowing transactions involved in WAW conflicts to proceed to subsequent phases.
Second, PDCC resolves false aborts through re-validation while preserving the relative order of transactions, whereas Aria relies on deterministic reordering to rearrange transactions within a batch.
Third, PDCC resolves WAW conflicts after re-validation according to the overwrite semantics of serial execution, removing Aria's restriction that each key can be updated by at most one transaction within a batch.
Fourth, PDCC dynamically adjusts the batch size according to the observed contention level, whereas Aria uses a fixed batch size.
Finally, PDCC provides a constructive proof of serializability by explicitly deriving the equivalent serializable order, whereas Aria provides only an existence proof.

As shown in Figure~\ref{fig:OE}, PDCC is orthogonal to the underlying transaction ordering protocol, requiring only a globally agreed transaction sequence as input. 
In blockchain systems, PDCC naturally fits the OE architecture, where BFT consensus establishes the global transaction order and PDCC drives execution. 
Similarly, in deterministic database systems \cite{AnEvaluationoftheAdvantagesandDisadvantagesofDeterministicDatabaseSystems}, a CFT-based sequencing layer can establish the global transaction order. Once the global order is established, each node independently executes transactions via PDCC to reach identical serializable outcomes.

We integrate PDCC into ChainMaker and evaluate its performance using the YCSB and SmallBank benchmarks. Experimental results show that PDCC improves throughput by up to 14.4$\times$ over the state-of-the-art baseline Aria \cite{aria}. Furthermore, by eliminating the serial primary-replica dependency between primary and replica nodes, PDCC enhances the execution-layer performance of ChainMaker by up to 4.2$\times$.

\section{Background}
In this section, we formalize the world state, review serializability and determinism, and introduce ChainMaker.

\subsection{World State}
\label{WorldState}
In blockchain systems, the global database state maintained at any point in time is referred to as the \emph{world state}.
Specifically, we model the world state $S$ as a key-value mapping from a key space $\mathcal{K}$ to a value domain $\mathcal{V}$:
\begin{equation*}
	S: \mathcal{K} \rightarrow \mathcal{V}
\end{equation*}
In traditional distributed databases, database capacity can scale out across nodes, and the key space $\mathcal{K}$ can consequently expand with the system's storage capacity.
In contrast, blockchain systems based on Replicated State Machines maintain a full copy of the database at every node.
Therefore, adding nodes does not expand the world state's key space or database capacity; the same world state is replicated across all nodes.

\subsection{Serializability}
Serializability \cite{Concurrencycontrolandrecoveryindatabasesystems,ConcurrencyControlinDistributedDatabaseSystems} is the fundamental requirement for any concurrent processing protocol. 
It requires the outcome of a concurrent execution to be equivalent to executing transactions serially in some order, as formally defined below.
\begin{definition}[Serializability]
	\label{def:serializability}
	Let $S$ be the initial world state and $T = \langle \mathit{TX}_1, \mathit{TX}_2, \dots, \mathit{TX}_n \rangle$ be an ordered sequence of input transactions. A concurrent execution is serializable if it yields an outcome \emph{equivalent} to the one reached by a serial execution of some permutation $\pi(T)$.
	Here, the permutation \(\pi(T)\) is defined as the \emph{serializable order} of that concurrent execution.
\end{definition}

The concept of \emph{equivalence} in Definition~\ref{def:serializability} refers to \emph{behavioral equivalence} rather than merely \emph{final-state serializability (FSR)}.
Specifically, behavioral equivalence requires each transaction $\mathit{TX}_i$ to exhibit the same observable behavior as in its assigned position within the serial order $\pi(T)$, including consistent read results and corresponding writes, thereby yielding an identical final state.
In contrast, FSR is a weaker criterion that requires only the final world state $S_{\text{concurrent}}$ produced by concurrent execution to match the state $S_{\text{serial}}$ resulting from some serial execution; it does not constrain intermediate behavior.

\subsection{Determinism}
Determinism is a critical property that ensures all participating nodes, starting from an identical initial world state and processing the same transaction sequence, arrive at an identical final state.

\begin{definition}[Determinism]
	\label{def:Determinism}
	Given an initial world state $S$ and an ordered sequence of input transactions $T = \langle \mathit{TX}_1, \mathit{TX}_2, \dots, \mathit{TX}_n \rangle$, a concurrency control protocol is defined as deterministic if, for any independent execution instances of $T$ on $S$, the resulting serializable order $\pi(T)$ remains invariant.
\end{definition}

Once nodes establish the total order of the input transaction sequence through consensus, determinism allows each node to execute the protocol independently without further inter-node coordination.
Because all nodes produce the same serializable order $\pi(T)$, they follow the same state transition trajectory and consequently arrive at an identical final world state.

\begin{figure}[t]
	\centering
	\includegraphics[width=0.9\columnwidth]{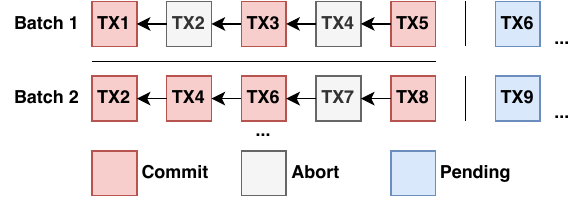} 
	\caption{Example of batch-processing paradigm}
	\label{ExampleofTransactionBatchExecutioninPDCC}
\end{figure}

\subsection{ChainMaker}
\label{ChainMaker}
ChainMaker, a prominent consortium blockchain in China holding the top domestic market share for four consecutive years \cite{BeijingGov2026ChainMaker}, was released in 2021. It currently adopts a non-deterministic concurrency control protocol based on OCC \cite{OCC}, relying on the two-stage execution architecture (Figure~\ref{fig:twostage}) to guarantee state consistency across the network.
In ChainMaker's implementation, in the first stage (\emph{execution}), the primary node executes transactions in parallel in a randomized order. If a transaction passes validation, its write set is immediately applied to the world state; otherwise, it is rolled back and awaits re-execution. Upon completing all transactions within a block, the primary node constructs a \emph{Directed Acyclic Graph (DAG)} to capture inter-transaction dependencies as the \emph{scheduling metadata}, and attaches it to the proposed block.
In the second stage (\emph{replay}), replica nodes extract the DAG upon receiving the block. By iteratively executing all currently available zero-out-degree transactions in parallel while respecting the DAG dependencies, each replica node reproduces the same serializable state as the primary node.
This non-deterministic protocol under the two-stage architecture exhibits three intrinsic characteristics:

\emph{(i)~Cumulative Latency:}
ChainMaker's non-deterministic concurrency control introduces a strict sequential dependency between the primary node and replica nodes. Consequently, the overall execution latency is the sum of the execution stage and the replay stage.
\emph{(ii)~Metadata Dependency:}
The replay stage cannot function independently; its execution is strictly contingent upon the scheduling metadata (in the form of the DAG) generated during the execution stage.
\emph{(iii)~Efficient Replay:}
The replay stage inherently achieves higher throughput, because it is completely decoupled from conflict resolution since all inter-transaction conflicts are already resolved during the execution stage. Replica nodes merely replay the transactions based on the provided scheduling metadata.

\section{PDCC Design}
In this section, we introduce the batch-processing paradigm and the seven-phase deterministic flow of PDCC. We then compare its re-validation mechanism with Aria's reordering, present the dynamic batching mechanism, establish its serializability and determinism, and finally discuss the phantom problem.

\subsection{Batch-Processing Paradigm}

PDCC achieves deterministic execution by iteratively processing transactions in batches. 
As illustrated in Figure~\ref{ExampleofTransactionBatchExecutioninPDCC}, given a globally ordered sequence of $N$ transactions, PDCC selects the five transactions with the smallest indices as the first batch. It then commits the conflict-free transactions and aborts the remaining ones, which are prepended to the pending sequence while preserving their original order. 
The next batch is selected in the same manner, and the process repeats until all transactions are committed.

\subsection{Detailed Description of PDCC}
\label{DetailedDescriptionofPDCC}
\begin{figure}[t]
	\centering
	\includegraphics[width=0.9\linewidth]{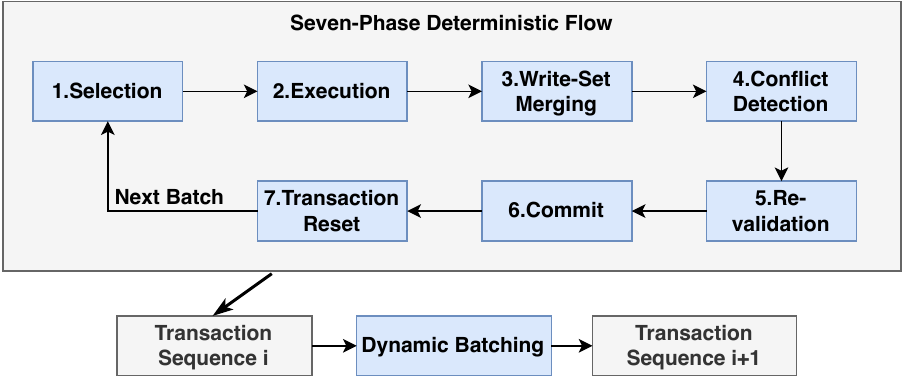}
	\caption{Overview of the PDCC transaction processing flow}
	\label{fig:OverallFolw}
\end{figure}

As illustrated in Figure~\ref{fig:OverallFolw}, PDCC adopts a seven-phase deterministic flow to process transactions in each round: (1)~\emph{Selection}, (2)~\emph{Execution}, (3)~\emph{Write-Set Merging}, (4)~\emph{Conflict Detection}, (5)~\emph{Re-validation}, (6)~\emph{Commit}, and (7)~\emph{Transaction Reset}. 
In addition, PDCC employs a dynamic batching mechanism to adapt the batch size according to the contention intensity observed during transaction sequence processing. 
Each phase of the flow is deterministic, ensuring that the entire protocol remains deterministic. 
The details of these components are provided as follows:

\textbf{Phase 1: Selection.}
Let $B$ denote the batch size, i.e., the number of transactions processed in each round.
Given a transaction sequence with a global order, PDCC deterministically selects the $B$ transactions with the smallest indices for the current round.

\textbf{Phase 2: Execution.}
For all selected transactions, PDCC executes them in parallel against the current world state. Once the execution is complete, PDCC caches the read set $\mathit{RS(TX_i)}$ and the write set $\mathit{WS(TX_i)}$ for each transaction.
The write sets are not applied to the world state during this phase; therefore, all transactions execute against the same unchanged world state.

\textbf{Phase 3: Write-Set Merging.}
After execution, PDCC merges the write sets of all transactions in the current batch to construct a master write-set table $\mathit{MasterWS}$. For each state key, $\mathit{MasterWS}$ maintains the transaction indices of all transactions that write the key in ascending order.
Specifically, as shown in Algorithm~\ref{alg:write_set_merging}, PDCC traverses the transactions in ascending order of their global indices.
For each transaction $\mathit{TX}_i$, its write set is scanned and $i$ is appended to the corresponding entry for each written state key. Since transactions are processed in index order, the transaction indices maintained for each key in $\mathit{MasterWS}$ are naturally sorted in ascending order.
This sorted structure enables an early-stop optimization in the subsequent Conflict Detection phase.
\begin{algorithm}[t]
	\caption{Write-Set Merging}
	\label{alg:write_set_merging}
	
	\SetAlgoVlined
	
	\SetKwInOut{Input}{Input}
	\SetKwInOut{Output}{Output}
	\Input{Batch of executed transactions $\mathcal{T} = \{\mathit{TX}_0, \mathit{TX}_1, \dots, \mathit{TX}_{B-1}\}$; \\
		Write set $\mathit{WS(TX_i)}$ for each transaction}
	\Output{Master write-set table $\mathit{MasterWS}$}
	
	\BlankLine
	Initialize $\mathit{MasterWS} \leftarrow \emptyset$\;
	
	\BlankLine
	
	\For{$i \leftarrow 0$ \KwTo $B-1$}{
		\ForEach{$k \in WS(\mathit{TX}_i)$}{
			$\mathit{MasterWS}[k] \leftarrow \mathit{MasterWS}[k] \mathbin{\|} i$\;
		}
	}
	
	\Return $\mathit{MasterWS}$\;
\end{algorithm}

Unlike Aria, which records only the minimum transaction index that writes each key and directly aborts transactions with larger indices involved in WAW conflicts, PDCC maintains the transaction indices of all writers for each key in $\mathit{MasterWS}$. 
This allows all transactions involved in WAW conflicts to proceed to subsequent phases, where the conflicts are resolved during Phase 6 (Commit) according to the transaction-index order.

\textbf{Phase 4: Conflict Detection.}
Once the $\mathit{MasterWS}$ is generated, PDCC leverages it to perform conflict detection. In this phase, PDCC uses the serial execution semantics of transactions as the validation criteria to determine whether each transaction can be committable in the current round. We now introduce a specific type of dependency used in PDCC to decide transaction commitability:
\begin{definition}[RAW]
	A transaction $\mathit{TX}_i$ has a Read-After-Write (RAW) dependency on a preceding transaction if $\mathit{TX}_i$ attempts to read a record that has been written by that preceding transaction.
\end{definition}
Consider a batch of three transactions with the serial execution order: $\mathit{TX}_1 \to \mathit{TX}_2 \to \mathit{TX}_3$. Under this order, when $\mathit{TX}_3$ reads a key, it should ideally perceive the world state that reflects the updates previously made by $\mathit{TX}_1$ and $\mathit{TX}_2$. 
However, during Phase 2 (Execution), PDCC executes all transactions in parallel against the same world state to maximize parallelism. Consequently, $\mathit{TX}_3$ reads a stale value rather than the updated value written by preceding transactions.
This execution of $\mathit{TX}_3$ is inconsistent with the predefined serial order and therefore cannot be committable.
Therefore, the validation criterion in this phase is defined as:

\begin{algorithm}[t]
	\caption{Conflict Detection}
	\label{alg:conflict_detection}
	
	\SetAlgoVlined
	
	\SetKwInOut{Input}{Input}
	\SetKwInOut{Output}{Output}
	\Input{Batch of executed transactions $\mathcal{T} = \{\mathit{TX}_0, \mathit{TX}_1, \dots, \mathit{TX}_{B-1}\}$; \\
		Read set $\mathit{RS(TX_i)}$ for each transaction; \\
		Master write-set table $\mathit{MasterWS}$}
	\Output{Abort flags $\mathcal{A}$; Conflict dependency sets $\mathcal{D}$}
	
	\BlankLine
	Initialize $\mathcal{A} \leftarrow \{false, \dots, false\}$, $\mathcal{D} \leftarrow \{\emptyset, \dots, \emptyset\}$\;
	
	\BlankLine
	\ForEach{$\mathit{TX}_i \in \mathcal{T}$}{
		$\mathit{Predecessors} \leftarrow \emptyset$\;
		\ForEach{$k \in RS(\mathit{TX}_i)$}{
			\If{$k \in \mathit{MasterWS}$}{
				\ForEach{$j \in \mathit{MasterWS}[k]$}{
					\If{$j < i$}{
						$\mathit{Predecessors} \leftarrow \mathit{Predecessors} \cup \{j\}$\;
					}
					\lElse{break}
				}
			}
		}
		\If{$\mathit{Predecessors} \neq \emptyset$}{
			$\mathcal{A}[i] \leftarrow true$, $\mathcal{D}[i] \leftarrow \mathit{Predecessors}$\;
		}
	}
	\Return $\mathcal{A}, \mathcal{D}$\;
\end{algorithm}

\begin{prule}[Validation Criterion]
	\label{rule:validation}
	A transaction $\mathit{TX}_i$ is aborted  if it has a RAW dependency on any preceding transaction $\mathit{TX}_j$ ($j < i$). Conversely, $\mathit{TX}_i$ is committable if it has no RAW dependencies on any of its preceding transactions within the same batch.
\end{prule}

Algorithm~\ref{alg:conflict_detection} shows how PDCC performs conflict detection. For each transaction $\mathit{TX}_i$, PDCC iterates through its read set $\mathit{RS(TX_i)}$ and checks whether each key $k$ exists in $\mathit{MasterWS}$. If so, PDCC examines the transaction indices stored in $\mathit{MasterWS}[k]$ and collects every preceding transaction $j < i$ as a RAW dependency, indicating that a preceding transaction has modified a key subsequently read by $\mathit{TX}_i$. Since these transaction indices are maintained in ascending order, the scan can terminate early via a \texttt{break} once an index $j > i$ is encountered, as all subsequent indices are guaranteed to be larger than $j$. PDCC does not abort upon detecting the first RAW dependency; instead, it scans all keys in $\mathit{RS(TX_i)}$ to collect the complete set of preceding dependencies, which is required by the subsequent Re-validation phase. If at least one preceding transaction is identified, $\mathit{TX}_i$ is marked as aborted and all such predecessors are recorded in $\mathit{Predecessors}$. Conversely, if no preceding transaction is found for any read key, $\mathit{TX}_i$ remains valid for commitment.

In terms of liveness, regardless of how severe the conflicts are, the transaction with the smallest index is guaranteed to be committable, as no preceding transaction can exist to create a RAW dependency for it.



\textbf{Phase 5: Re-validation.}
At first glance, the protocol completes the process by applying state updates for committable transactions and re-inserting aborted transactions into the pending transaction sequence for subsequent rounds. However, this view overlooks a critical question: whether these aborted transactions are indeed precluded from being committable within the current batch.

\begin{figure}[t]
	\centering
	\includegraphics[width=0.98\linewidth]{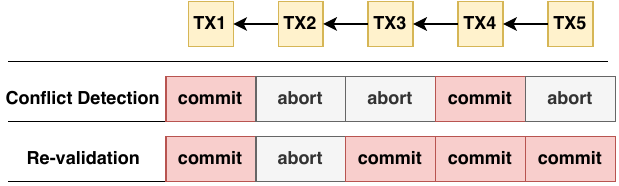} 
	\caption{Rescuing false aborts via re-validation}
	\label{fig:revalidation_example}
\end{figure}

To illustrate this potential for further optimization, let us examine the example shown in Figure~\ref{fig:revalidation_example}.
Therein, the read/write access patterns for each transaction are defined where
$\mathit{TX}_1$: read($k_1$), write($k_2$); 
$\mathit{TX}_2$: read($k_2$), write($k_3$); 
$\mathit{TX}_3$: read($k_3$), write($k_4$); 
$\mathit{TX}_4$: read($k_5$), write($k_1$); 
$\mathit{TX}_5$: read($k_3$), write($k_3$). 
In Phase 4 (Conflict Detection), $\mathit{TX}_1$ is guaranteed to be identified as committable because it is the first transaction in the batch and thus immune to RAW conflicts.
In contrast, $\mathit{TX}_2$ is marked as aborted because it attempts to read $k_2$, which was updated by $\mathit{TX}_1$, thereby triggering a RAW conflict. Similarly, both $\mathit{TX}_3$ and $\mathit{TX}_5$ are flagged for abort due to their dependency on $k_3$, which was modified by $\mathit{TX}_2$. Lastly, $\mathit{TX}_4$ successfully passes the detection and is marked as committable, since no preceding transactions $\{\mathit{TX}_1, \mathit{TX}_2, \mathit{TX}_3\}$ modify its read key $k_5$. 
As a result, only $\mathit{TX}_1$ and $\mathit{TX}_4$ are initially eligible for commitment in Phase 4 (Conflict Detection).
The goal of the Re-validation phase is to identify and recover false aborts using Rule~\ref{rule:re-evaluation}:
\begin{prule}[Re-validation]
	\label{rule:re-evaluation}
	In ascending order, check each aborted transaction; for each such transaction, if all preceding transactions that caused its abort are currently in an aborted state, the transaction is re-marked as committable.
\end{prule}

To illustrate how Rule~\ref{rule:re-evaluation} is applied, we revisit the example shown in Figure~\ref{fig:revalidation_example}:
(i) For $\mathit{TX}_2$, since its dependency $\mathit{TX}_1$ is guaranteed to be committable, the abort of $\mathit{TX}_2$ remains necessary to prevent it from reading stale data.
(ii) For $\mathit{TX}_3$, although it was initially marked as aborted due to a conflict with $\mathit{TX}_2$, the subsequent abort of $\mathit{TX}_2$ eliminates this dependency. Consequently, $\mathit{TX}_3$ is identified as a false abort and re-marked as committable.
(iii) For $\mathit{TX}_5$, the dependency on $\mathit{TX}_2$ disappears after $\mathit{TX}_2$ is aborted. Therefore, $\mathit{TX}_5$ is also recognized as a false abort and re-marked as committable.
Thus, after Re-validation, the four transactions $\mathit{TX}_1$, $\mathit{TX}_3$, $\mathit{TX}_4$, and $\mathit{TX}_5$ become committable in the current batch, instead of only $\mathit{TX}_1$ and $\mathit{TX}_4$ after Phase 4 (Conflict Detection).

Algorithm~\ref{alg:revalidation} presents this procedure. PDCC scans the transactions in ascending order of their indices and examines only those marked as aborted. For each aborted transaction $\mathit{TX}_i$, PDCC checks all transactions in its dependency set $\mathcal{D}[i]$. If every dependency is also marked as aborted, $\mathit{TX}_i$ is identified as a false abort and its abort flag is reset to false, making it committable in the current batch. Otherwise, $\mathit{TX}_i$ remains aborted. Since the transactions are examined in ascending order, the status of each preceding dependency has already been determined when $\mathit{TX}_i$ is processed.

Re-validation incurs negligible overhead, as it only inspects the in-memory abort flags $\mathcal{A}$ and conflict dependency sets $\mathcal{D}$, accounting for less than 0.3\% of PDCC's total processing time (see Section~\ref{PerformanceBreakdown}).


\textbf{Phase 6: Commit.}
All committable transactions apply their write sets to the world state in this phase. To explain why these updates can be applied safely and deterministically, we first introduce a conflict type that is relevant to the commit procedure.

\begin{definition}[WAW]
	A transaction $\mathit{TX}_i$ has a Write-After-Write (WAW) conflict with a preceding transaction if $\mathit{TX}_i$ attempts to write a record that has been written by that preceding transaction.
\end{definition}

Although all committable transactions are free of RAW conflicts, WAW conflicts may still arise when multiple committable transactions update the same key. 
If these write sets were applied independently and concurrently, their updates could be applied in an arbitrary order, thereby compromising determinism. 
Furthermore, this application would violate the predetermined transaction order, causing the resulting world state to no longer be equivalent to that of the serial execution under the predetermined order, thereby compromising serializability.
To prevent this issue, PDCC needs to preserve the predetermined transaction order during state updates. Accordingly, PDCC adopts the following rule:

\begin{algorithm}[t]
	\caption{Re-validation}
	\label{alg:revalidation}
	
	\SetAlgoVlined
	
	\SetKwInOut{Input}{Input}
	\SetKwInOut{Output}{Output}
	
	\Input{Abort flags $\mathcal{A}$; Conflict dependency sets $\mathcal{D}$}
	\Output{Updated abort flags $\mathcal{A}$}
	
	\BlankLine
	\For{$i \leftarrow 0$ \KwTo $B-1$}{
		\If{$\mathcal{A}[i] = true$}{
			$isRescued \leftarrow true$\;
			
			\BlankLine
			\ForEach{$j \in \mathcal{D}[i]$}{
				\If{$\mathcal{A}[j] = false$}{
					$isRescued \leftarrow false$\;
					break\;
				}
			}
			
			\BlankLine
			\If{$isRescued = true$}{
				$\mathcal{A}[i] \leftarrow false$
			}
		}
	}
	\Return $\mathcal{A}$\;
\end{algorithm}

\begin{prule}[Commit Rule]
	\label{rule:Commit}
	PDCC aggregates the write sets of all committable transactions. When multiple updates target the same key, PDCC retains the update with the highest transaction index, thus forming a state update, denoted by $\Delta S$, which is then applied to the world state.
\end{prule}

\begin{figure}[t]
	\centering
	\includegraphics[width=0.9\linewidth]{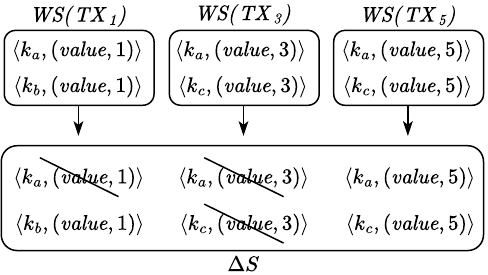} 
	\caption{Formation of the state update $\Delta S$}
	\label{fig:commitrule}
\end{figure}

The Commit Rule~\ref{rule:Commit} faithfully reproduces the overwrite semantics of serial execution in which all committable transactions are executed in ascending order of their indices: when multiple committable transactions write the same key, the write of a later transaction overwrites that of an earlier transaction. 
Consequently, the transaction with the highest index determines the final value of the corresponding key.
Figure~\ref{fig:commitrule} illustrates the formation of the state update $\Delta S$ for the committable transactions. Specifically, $\mathit{TX}_1$ writes $k_a$ and $k_b$, $\mathit{TX}_3$ writes $k_a$ and $k_c$, while $\mathit{TX}_5$ writes $k_a$ and $k_c$. For $k_a$, all three transactions perform writes, and the write of $\mathit{TX}_5$ is retained because it has the highest transaction index. Similarly, for $k_c$, both $\mathit{TX}_3$ and $\mathit{TX}_5$ perform writes, and the write of $\mathit{TX}_5$ is retained. The write of $\mathit{TX}_1$ to $k_b$ is retained as it is the only write to this key. Therefore, $\Delta S$ contains the writes to $k_b$ from $\mathit{TX}_1$ and to $k_a$ and $k_c$ from $\mathit{TX}_5$.

Unlike Aria's WAW restriction, which restricts each key to be updated by at most one transaction within a batch, PDCC allows multiple transactions to update the same key while preserving both serializability and determinism.

\textbf{Phase 7: Transaction Reset.}
After the world state has been updated, all aborted transactions are ordered by their transaction indices and reinserted into the head of the pending transaction sequence for reprocessing. 
This deterministic insertion rule ensures that all nodes obtain an identical updated pending transaction sequence. Combined with the deterministic selection rule in Phase 1, this guarantees that all nodes select an identical batch of transactions for processing in the next round.
This iterative process continues until no transactions remain in the pending transaction sequence, at which point the processing of the transaction sequence is complete.

\subsection{PDCC’s Re-validation vs. Aria’s Reordering}
\label{PDCC’sRe-validationvs.Aria’sReordering}

Aria improves the commit rate through a reordering mechanism that adjusts the relative order of transactions within a batch. Specifically, a transaction can be committed if it does not simultaneously exhibit both RAW and WAR dependencies on preceding transactions with smaller indices~\cite{aria}. However, this mechanism imposes a strict restriction on WAW conflicts: each key can be updated by at most one transaction within a batch. Transactions involved in WAW conflicts are aborted before entering Aria’s reordering procedure. Therefore, Aria’s reordering procedure can only operate on the subset of transactions that are free of WAW conflicts.
In contrast, PDCC preserves the transaction-index order within a batch and applies Re-validation to all aborted transactions to recover those that can be safely committed without changing the relative order of transactions within the batch.
PDCC then resolves WAW conflicts according to the overwrite semantics of serial execution.
This follows from the fact that PDCC never changes the relative order of transactions within a batch.
Therefore, when multiple transactions write the same key, their updates can be deterministically applied in transaction-index order, with later writes overwriting earlier ones during the Commit phase. 

The major limitation of Aria is its prohibition of WAW conflicts within a batch. As contention intensifies, many transactions are discarded due to WAW conflicts, and this problem becomes even more severe under high write ratios. As a result, the reordering mechanism can only be applied to a small fraction of transactions that are free of WAW conflicts, thereby limiting its ability to identify additional transactions that can be committed. 

\subsection{Dynamic Batching Mechanism}
Unlike Aria, which uses a fixed batch size, PDCC dynamically adjusts the batch size according to the observed contention level.
Specifically, under low-contention workloads, a larger batch size is advantageous because minimal inter-transaction interference allows most transactions to be committed within a batch, thus reducing the number of PDCC's rounds and the associated processing overhead, thereby maximizing throughput.  
Conversely, under high-contention workloads, a smaller batch size yields better performance. This is because when a large batch is used in such scenarios, the validation depth, i.e., the number of preceding transactions that each transaction must validate against, increases. 
Consequently, transactions positioned later in the batch must examine a substantially larger set of preceding transactions and are therefore much more likely to encounter conflicts, leading to more transaction aborts.

Therefore, we propose a lightweight and effective dynamic batching mechanism for batch size $B$. Specifically, we maintain two candidate batch sizes: a default large batch size $B_{\text{large}}$ and a smaller batch size $B_{\text{small}}$. 
After processing a transaction sequence, the dynamic batching mechanism analyzes the contention intensity observed during the processing of this sequence. 
If the contention is high, it selects $B_{\text{small}}$ for processing the next transaction sequence; otherwise, it selects $B_{\text{large}}$. 
This adaptive adjustment allows PDCC to use a larger batch size under low contention to maximize parallelism and a smaller batch size under high contention to avoid excessive conflicts.
Algorithm~\ref{alg:dynamicbatch} presents the dynamic batching adjustment procedure. Given the number of transactions $\mathit{txcount}$ and the current batch size $B$, PDCC first computes the theoretical number of rounds under an ideal conflict-free scenario as $\mathit{baseRound} = \lceil \mathit{txcount}/B\rceil$. It then compares $\mathit{baseRound}$ with the actual number of execution rounds $\mathit{actualRound}$ and computes the round deviation $\Delta R = \mathit{actualRound} - \mathit{baseRound}$. A larger $\Delta R$ indicates that more transactions are reprocessed due to conflicts and therefore reflects a higher contention level. Based on $\Delta R$, PDCC employs a hysteresis-style dual-threshold switching mechanism~\cite{hysteresisswitching}. When $B = B_{\text{large}}$ and $\Delta R$ exceeds $\mathit{Threshold}_{\text{L2S}}$, PDCC switches to $B_{\text{small}}$. Conversely, when $B = B_{\text{small}}$ and $\Delta R$ falls below $\mathit{Threshold}_{\text{S2L}}$, PDCC switches back to $B_{\text{large}}$.

\begin{algorithm}[t]
	\caption{Dynamic Batching Mechanism}
	\label{alg:dynamicbatch}
	
	\SetAlgoVlined
	
	\SetKwInOut{Input}{Input}
	\SetKwInOut{Output}{Output}
	
	\Input{Current batch size $B$; $\mathit{txcount}$; $\mathit{actualRound}$}
	\Output{Updated batch size $B$}
	
	\BlankLine
	$\mathit{baseRound}
	\leftarrow
	\lceil \mathit{txcount}/B\rceil$\;
	
	$\Delta R
	\leftarrow
	\mathit{actualRound}
	-
	\mathit{baseRound}$\;
	
	\BlankLine
	\If{$B
		=
		B_{\text{large}}$}{
		
		\If{$\Delta R >
			\mathit{Threshold}_{\text{L2S}}$}{
			$B
			\leftarrow
			B_{\text{small}}$\;
		}
	}
	
	\BlankLine
	\If{$B
		=
		B_{\text{small}}$}{
		
		\If{$\Delta R <
			\mathit{Threshold}_{\text{S2L}}$}{
			$B
			\leftarrow
			B_{\text{large}}$\;
		}
	}
	
	\Return $B$\;
\end{algorithm}

The proposed mechanism is lightweight, as it only computes the round deviation $\Delta R$ and performs a threshold comparison.
Even when a configuration switch is triggered, updating $B$ only requires a simple assignment operation. Hence, the mechanism introduces negligible overhead.
A detailed ablation study of this mechanism in Section~\ref{Dynamic Batching Ablation Study} validates its effectiveness.

\subsection{Serializability and Determinism of PDCC}
\label{SerializabilityandDeterminismthery}

\subsubsection{Serializability}
We establish the serializability of PDCC by explicitly deriving its equivalent serializable order $\pi(T)$. The derivation proceeds in two steps, formalized by Theorem~\ref{thm:intra-batch} and Theorem~\ref{thm:inter-batch}.

\begin{theorem} \label{thm:intra-batch}
	Within a single batch, the equivalent serializable order of PDCC is formed by arranging all committed transactions in ascending order of their transaction indices.
\end{theorem}

\begin{proof}
	Let $S$ denote the world state at the beginning of the batch, and let
	$\pi(\mathcal{B})$ be the sequence of all committed transactions arranged in ascending order of their transaction indices.
	For read consistency, consider any committed transaction $\mathit{TX}_i$.
	During Phase 2 (Execution), $\mathit{TX}_i$ reads exclusively from $S$.
	Moreover, $\mathit{TX}_i$ has no RAW dependency on any preceding transaction
	in $\pi(\mathcal{B})$ by the Conflict Detection and Re-validation rules. Therefore,
	$\mathit{TX}_i$ reads the same values under the serial execution order
	$\pi(\mathcal{B})$ as it does during parallel execution.
	For write consistency, consider any state key $k$. If multiple committed
	transactions write $k$, let $\mathit{TX}_j$ be the one with the highest
	transaction index. Since transactions in $\pi(\mathcal{B})$ are ordered by ascending
	indices, the write to $k$ by $\mathit{TX}_j$ overwrites all preceding writes
	to $k$ in the serial execution. PDCC's Commit Rule likewise retains only the
	write to $k$ from $\mathit{TX}_j$. 
	Therefore, PDCC produces the same read results and final state as the serial
	execution of $\pi(\mathcal{B})$. Hence, $\pi(\mathcal{B})$ is an equivalent serializable order for
	the batch.
\end{proof}

\begin{theorem} \label{thm:inter-batch}
	Within an entire transaction sequence, the equivalent serializable order of PDCC is the sequential concatenation of the serializable orders of its constituent batches, ordered by their batch indices in ascending order.
\end{theorem}

\begin{proof}
	Let the transaction sequence be partitioned into $m$ batches
	$\mathcal{B}_1, \mathcal{B}_2, \dots, \mathcal{B}_m$, and let $\pi(\mathcal{B}_r)$ denote the equivalent
	serializable order of batch $\mathcal{B}_r$ established by
	Theorem~\ref{thm:intra-batch}.
	Let $S_r$ denote the world state after the Commit phase of batch $\mathcal{B}_r$,
	with $S_0$ being the world state before processing the transaction
	sequence. PDCC does not start executing $\mathcal{B}_{r+1}$ until $\mathcal{B}_r$ has
	completed its Commit phase. Therefore, $\mathcal{B}_{r+1}$ executes against the
	world state $S_r$ produced by the preceding batch.
	By Theorem~\ref{thm:intra-batch}, each batch $\mathcal{B}_r$ is equivalent to the
	serial execution of $\pi(\mathcal{B}_r)$. Since the batches are processed
	sequentially, the overall execution is therefore equivalent to the serial
	execution of
	\[
	\pi(\mathcal{B}_1) \circ \pi(\mathcal{B}_2) \circ \cdots \circ \pi(\mathcal{B}_m),
	\]
	where $\circ$ denotes sequence concatenation. Thus, the equivalent
	serializable order of the entire transaction sequence is
	\[
	\pi(T) = \pi(\mathcal{B}_1) \circ \pi(\mathcal{B}_2) \circ \cdots \circ \pi(\mathcal{B}_m).
	\]
\end{proof}

The above analysis highlights another important distinction between PDCC and Aria in how serializability is established.
Aria establishes serializability through an existence-based argument: it proves that the transformed dependency graph is acyclic, and thus that a topological ordering exists that corresponds to a serializable schedule. In contrast, PDCC provides a constructive proof by explicitly deriving the equivalent serializable order $\pi(T)$. This explicit order not only enables direct experimental verification of serializability, but also provides auditability and traceability for production blockchains, allowing external parties to independently verify state transitions by replaying transactions serially in the $\pi(T)$ order.

\subsubsection{Determinism}

We establish the determinism of PDCC at two levels. 
First, we show that all
nodes produce an identical final world state with identical inputs.
Second, we show that the dynamic batching mechanism deterministically determines the batch size for the next transaction sequence.

\begin{theorem}
	\label{thm:sequence-determinism}
	Given an identical initial world state $S_0$, transaction sequence $T_0$,
	and batch size $B$, all nodes produce an identical final world state after
	processing the entire transaction sequence.
\end{theorem}

\begin{proof}
	Consider two arbitrary nodes $N_a$ and $N_b$ that start processing with
	identical inputs $(S_0,T_0)$ and the same batch size $B$. We first show that
	processing the first round produces identical outputs across the two nodes.
	
	\textit{Phase 1: Selection.}
	Since both nodes have the same $T_0$ and use the same batch size $B$, the
	deterministic selection rule selects the $B$ transactions with the smallest
	indices. Therefore, both nodes select an identical batch
	$T_{\mathrm{batch}}$.
	
	\textit{Phase 2: Execution.}
	Both nodes execute $T_{\mathrm{batch}}$ against the identical world state
	$S_0$. Since transaction execution is deterministic, each transaction
	produces identical read and write sets on both nodes.
	
	\textit{Phase 3: Write-Set Merging.}
	Given identical write sets and transaction indices,
	Algorithm~\ref{alg:write_set_merging} constructs an identical
	$\mathit{MasterWS}$ on both nodes.
	
	\textit{Phase 4: Conflict Detection.}
	Given identical read sets, $\mathit{MasterWS}$, and transaction indices,
	Algorithm~\ref{alg:conflict_detection} produces identical abort flags
	$\mathcal{A}$ and conflict dependency sets $\mathcal{D}$.
	
	\textit{Phase 5: Re-validation.}
	Given identical $\mathcal{A}$ and $\mathcal{D}$,
	Algorithm~\ref{alg:revalidation} processes transactions in the same
	ascending index order and therefore produces identical updated abort flags.
	
	\textit{Phase 6: Commit.}
	The set of committable transactions is therefore identical across both
	nodes. Given identical write sets, the Commit Rule retains the same
	highest-index write for each key. Hence, both nodes produce an identical
	state update $\Delta S$ and transition to an identical world state
	$S_1$.
	
	\textit{Phase 7: Transaction Reset.}
	Both nodes have the same set of aborted transactions. Applying the same
	deterministic insertion rule, both nodes produce an identical pending
	transaction sequence $T_1$.
	
	Therefore, the first round deterministically maps the identical input
	$(S_0,T_0)$ to the identical output $(S_1,T_1)$.
	The same argument applies to every subsequent round. Given identical
	$S_r$ and $T_r$ at the beginning of round $r+1$, the seven deterministic
	phases produce identical outputs $S_{r+1}$ and $T_{r+1}$ across the two
	nodes. Therefore, each round deterministically maps
	$(S_r,T_r)$ to $(S_{r+1},T_{r+1})$.
	
	\[
	(S_0,T_0)
	\xrightarrow{\text{Round 1}}
	(S_1,T_1)
	\xrightarrow{\text{Round 2}}
	(S_2,T_2)
	\rightarrow\cdots
	\]
	
	Thus, when the pending transaction sequence becomes empty, all nodes reach
	an identical final world state.
\end{proof}

\begin{theorem}
	\label{thm:batch-size-determinism}
	Given identical execution results and configuration parameters, the
	dynamic batching mechanism selects an identical batch size $B$ for the
	next transaction sequence after processing the current transaction
	sequence.
\end{theorem}

\begin{proof}
	Consider a transaction sequence processed by multiple nodes. By
	Theorem~\ref{thm:sequence-determinism}, all nodes execute the same sequence of
	rounds and produce identical intermediate world states and pending
	transaction sequences.
	Therefore, they require the same number of execution rounds,
	$\mathit{actualRound}$.
	Since the transaction sequence and the batch size
	used for its processing are identical, they also compute the same
	\[
	\mathit{baseRound} = \lceil \mathit{txcount}/B\rceil.
	\]
	Therefore, they obtain the same round deviation
	\[
	\Delta R
	=
	\mathit{actualRound}
	-
	\mathit{baseRound}.
	\]
	Given the identical $\Delta R$ and identical configuration parameters
	$B_{\mathrm{large}}$, $B_{\mathrm{small}}$,
	$\mathit{Threshold}_{\mathrm{L2S}}$, and
	$\mathit{Threshold}_{\mathrm{S2L}}$, Algorithm~\ref{alg:dynamicbatch}
	makes the same batch-size switching decision at every node. Therefore,
	all nodes select an identical batch size for the next transaction
	sequence.
\end{proof}

\subsection{The Phantom Problem} 
\label{sec:phantom_problem}
The phantom problem occurs when concurrent transactions insert, update, or delete records that fall within a range queried by another transaction (e.g., a smart contract querying all accounts with balances between 50 and 100).
Such phantom problems cannot be completely resolved by concurrency control protocols, including PDCC, Aria, or OCC.
This limitation stems from the fact that range queries target key intervals rather than explicit, single keys, rendering their precise read sets non-deterministic and dynamically dependent on runtime execution states. Consequently, these transactions cannot leverage precise read-write conflict detection for parallel scheduling. 
To guarantee serializability and determinism in production systems such as ChainMaker, transactions invoking iterators for range queries are flagged as \emph{special transactions}. 
During parallel processing, these special transactions are set aside. 
Once all standard transactions within the block have completed execution and committed their state updates, these special transactions are then executed serially in their predetermined relative order, thereby isolating range dependencies while preserving parallel throughput for point-access transactions.


\section{Evaluation}
\label{Evaluation}

\subsection{Experimental Setup}
\label{ExperimentalSetup}

\textbf{Hardware Environment.}
All experiments are conducted on a dedicated single-node Linux server equipped with two Intel(R) Xeon(R) Gold 5218 CPUs, providing a total of 32 physical cores. 
The machine consists of two NUMA nodes with 16 cores and 128 GB of local DDR4 RAM per node, and runs CentOS Linux 7 with kernel 3.10.0.
To ensure measurement stability, we disabled Simultaneous Multithreading (SMT) in the BIOS. 

\textbf{Software Environment.}
We conduct our evaluation within the ChainMaker v2.3.8 framework \cite{chainmaker_go_v238}, with PDCC and Aria integrated into the same codebase. For a fair comparison, PDCC and all baselines are built using Go 1.24 with default optimization flags. Smart contracts are developed in Rust and executed within the Wasmer virtual machine. The ChainMaker sdk-go \cite{chainmaker_sdk_go} client is deployed on a dedicated physical server and uses multiple goroutines to continuously issue transactions to the tested node via gRPC, ensuring that the generated blocks reach full capacity.

\textbf{Baselines.}
We compare PDCC against two representative protocols, ChainMaker and Aria, which represent non-deterministic and deterministic concurrency control, respectively.

\emph{ChainMaker:} The native OCC-based \cite{OCC} non-deterministic concurrency control protocol employed by ChainMaker under its two-stage execution architecture. The reported throughput measures the performance of the ChainMaker execution layer, including both the transaction execution stage on the primary node and the transaction replay stage on replica nodes.

\emph{Aria:} A state-of-the-art deterministic concurrency control protocol that does not require \textit{a priori} knowledge of read-write sets \cite{aria}. Since the original work of Aria has demonstrated its performance superiority over protocols such as Bohm \cite{BOHM}, PWV \cite{PWV}, Calvin \cite{Calvin}, and PB, we select Aria as the representative state-of-the-art protocol for comparison with PDCC. We follow all optimization techniques described in the original Aria implementation.

\textbf{Configuration.}
We configure the concurrency control protocols and the underlying ChainMaker system as follows:

\emph{Concurrency Control Configuration:}
When dynamic batching is disabled, PDCC's batch size $B$ is set to 5$\times$ the number of CPU cores. Aria's batch size is also set to 5$\times$ the number of CPU cores for a fair comparison. When dynamic batching is enabled, we set $B_{\text{large}}$ and $B_{\text{small}}$ to 10$\times$ and 1$\times$ the number of CPU cores, respectively. The control thresholds $\mathit{Threshold}_{\text{L2S}}$ and $\mathit{Threshold}_{\text{S2L}}$ are set to 13 and 5 rounds, respectively.

\emph{System Configuration:}
ChainMaker is configured as a single-node instance.
The consensus protocol is set to TBFT, a two-voting-phase BFT consensus protocol inspired by Tendermint \cite{tendermint}. System parameters follow ChainMaker's default configurations, including a block size (\texttt{block\_tx\_capacity}) of 1,000 transactions and a transaction pool limit (\texttt{max\_txpool\_size}) of 50,000 transactions.

\textbf{Workloads.}
We use two benchmarks, YCSB and SmallBank.

\emph{YCSB \cite{YCSB}:}
We encapsulate ten operations within a single transaction, with the read/write ratio configured as 8:2, 5:5, or 2:8. The read and write keys are sampled independently according to a Zipfian distribution, which inherently introduces a certain proportion of blind writes. In transaction processing systems, multiple reads or writes to the same key within a single transaction are collapsed into a single entry in the read-set or write-set. To reflect this, we ensure that the read keys are distinct from each other, as are the write keys. Overlap between the read-set and write-set is permitted (e.g., a transaction both reads and updates the same key), resulting in read-modify-write operations in addition to blind writes. The key space for YCSB is set to \emph{one million}.

\begin{figure*}[t]
	\centering
	
	\includegraphics[width=0.9\textwidth]{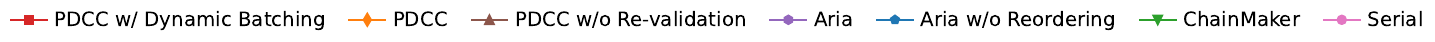}
	
	\vspace{2mm}
	
	\begin{subfigure}[b]{0.24\textwidth}
		\centering
		\includegraphics[width=\linewidth]{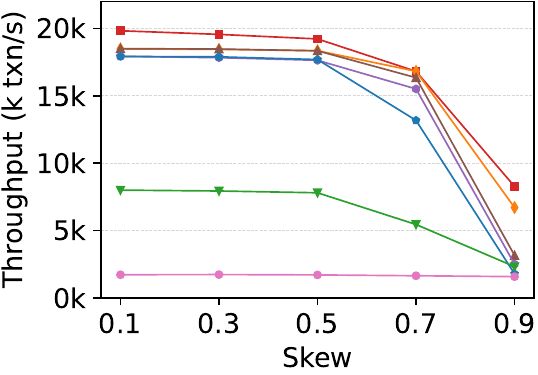}
		\caption{YCSB (R:W = 8:2)}
		\label{fig:ycsb82}
	\end{subfigure}
	\hfill
	\begin{subfigure}[b]{0.24\textwidth}
		\centering
		\includegraphics[width=\linewidth]{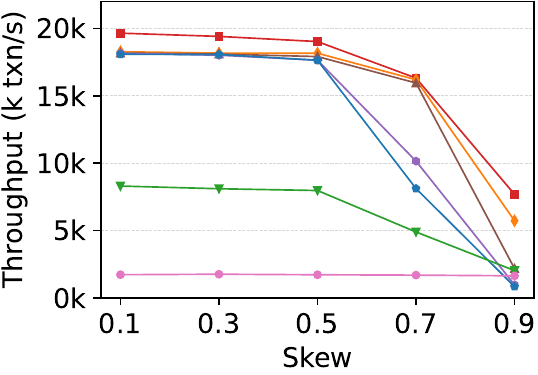}
		\caption{YCSB (R:W = 5:5)}
		\label{fig:ycsb55}
	\end{subfigure}
	\hfill
	\begin{subfigure}[b]{0.24\textwidth}
		\centering
		\includegraphics[width=\linewidth]{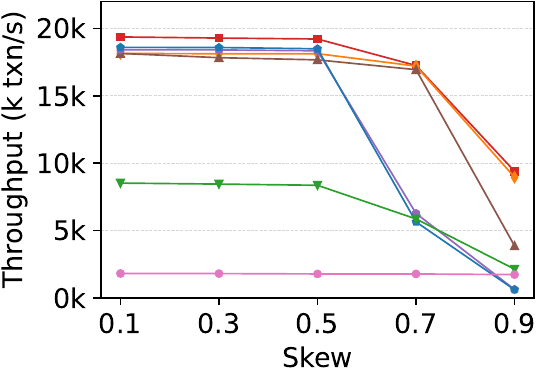}
		\caption{YCSB (R:W = 2:8)}
		\label{fig:ycsb28}
	\end{subfigure}
	\hfill
	\begin{subfigure}[b]{0.24\textwidth}
		\centering
		\includegraphics[width=\linewidth]{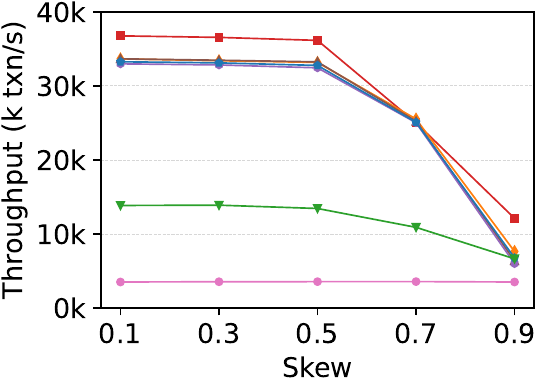}
		\caption{SmallBank}
		\label{fig:SmallBank}
	\end{subfigure}
	
	\caption{Throughput under different workloads}
	\label{fig:overall-performance}
\end{figure*}

\begin{figure*}[t]
	\centering
	
	\includegraphics[width=0.7\textwidth]{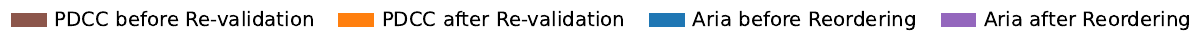}
	
	\vspace{2mm}
	
	\begin{subfigure}[b]{0.24\textwidth}
		\centering
		\includegraphics[width=\linewidth]{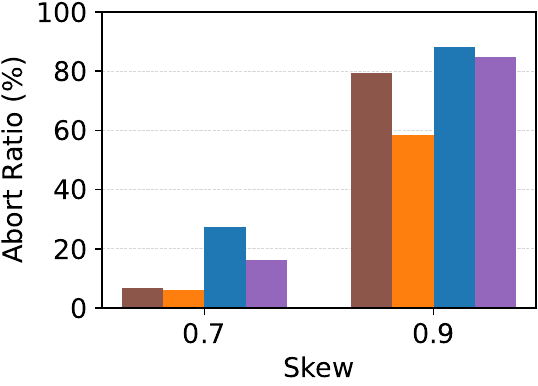}
		\caption{YCSB (R:W = 8:2)}
		\label{fig:ycsb82abortratio}
	\end{subfigure}
	\hfill
	\begin{subfigure}[b]{0.24\textwidth}
		\centering
		\includegraphics[width=\linewidth]{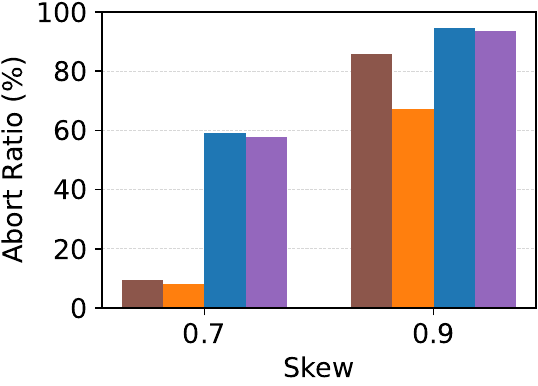}
		\caption{YCSB (R:W = 5:5)}
		\label{fig:ycsb55abortratio}
	\end{subfigure}
	\hfill
	\begin{subfigure}[b]{0.24\textwidth}
		\centering
		\includegraphics[width=\linewidth]{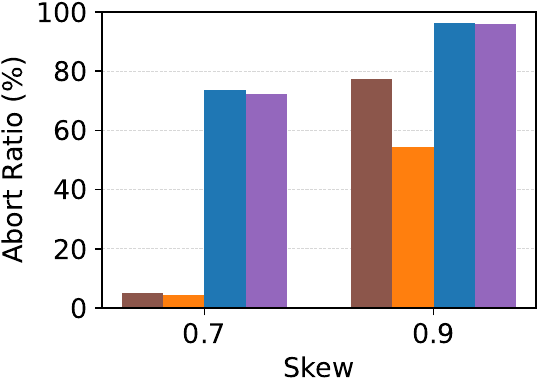}
		\caption{YCSB (R:W = 2:8)}
		\label{fig:ycsb28abortratio}
	\end{subfigure}
	\hfill
	\begin{subfigure}[b]{0.24\textwidth}
		\centering
		\includegraphics[width=\linewidth]{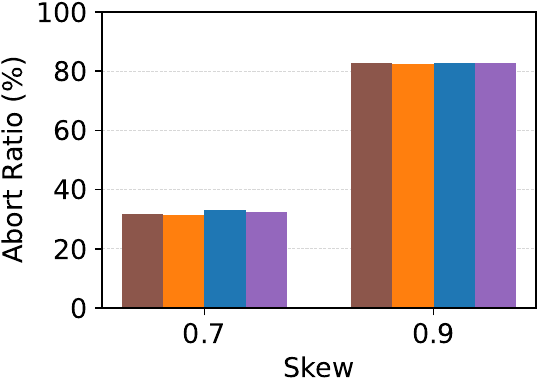}
		\caption{SmallBank}
		\label{fig:SmallBankabortratio}
	\end{subfigure}
	
	\caption{Abort rates before and after applying PDCC's Re-validation and Aria's Reordering under the same fixed batch size}
	\label{fig:abortratio}
\end{figure*}

\emph{SmallBank \cite{SMALLBANK}:}
Our SmallBank smart contract comprises three tables—Account, Saving, and Checking—and supports seven distinct methods: \texttt{create\_account}, \texttt{balance} (R3W0), \texttt{deposit\_checking} (R2W1), \texttt{transact\_saving} (R2W1), \texttt{amalgamate} (R5W3), \texttt{write\_check} (R3W1), and \texttt{send\_payment} (R4W2). While \texttt{create\_account} is utilized for initial account setup before testing, the remaining six methods represent different transaction types. In typical blockchain systems, read-only queries such as
\texttt{balance} are executed locally by peers and are not packaged into blocks. Consequently, we evaluate performance using only the five remaining write-capable transaction types. 
These five transaction types constitute a \textbf{read-modify-write (RMW)} workload, where every write operation is preceded by a read of the corresponding state and thus represents an RMW write rather than a blind write.
We initialize \emph{100,000} accounts, each with 100,000 tokens in both saving and checking balances. During testing, transactions are dispatched according to a specific workload distribution: \texttt{send\_payment} accounts for 40\% of the traffic, while \texttt{deposit\_checking}, \texttt{transact\_saving}, \texttt{amalgamate}, and \texttt{write\_check} each constitute 15\%.

\textbf{Performance Measurement.}
Since PDCC only optimizes transaction execution without modifying the consensus or communication protocols, we report \emph{execution-layer} throughput rather than end-to-end throughput.
To measure steady-state performance, we exclude the first five warm-up blocks of YCSB and the initial account-creation phase of SmallBank, as well as the final 50 blocks of both benchmarks, during which the client has stopped issuing new transactions and the system is draining the transaction pool. 
Only blocks generated during the steady-state, full-load period are considered, and all reported performance metrics are averaged over \emph{at least 100 consecutive blocks.}

\subsection{Correctness Validation}
\label{CorrectnessValidation}
We experimentally validate the serializability and determinism of PDCC under high contention to complement the theoretical analysis presented in Section~\ref{SerializabilityandDeterminismthery}.
For serializability, as proved in Section~\ref{SerializabilityandDeterminismthery}, after processing all transactions within a block, PDCC can explicitly derive a serializable order $\pi(T)$.
For each executed block, we re-execute all transactions serially according to $\pi(T)$ and compare the execution results with those produced by PDCC.
Across more than 10,000 consecutive blocks, PDCC consistently achieves equivalence with the corresponding serial execution.
For determinism, we repeatedly execute PDCC multiple times for each block under identical transaction inputs and compare the derived serializable orders across these parallel runs. Across all of the more than 10,000 consecutive blocks tested, the multiple executions of any given block consistently produce an identical $\pi(T)$.

\begin{figure*}[t]
	\centering
	
	\includegraphics[width=0.9\textwidth]{figures/legend}
	
	\vspace{2mm}
	
	\begin{subfigure}[b]{0.24\textwidth}
		\centering
		\includegraphics[width=\linewidth]{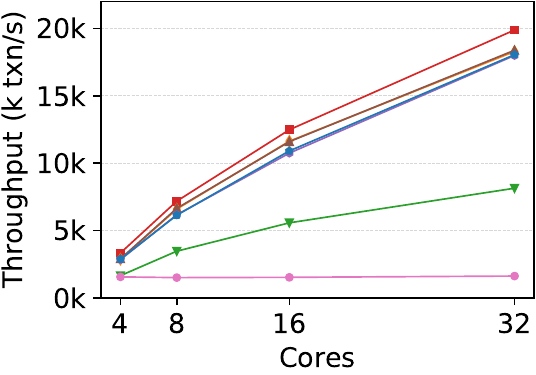}
		\caption{YCSB (R:W = 8:2)}
		\label{fig:ycsb82scaluni}
	\end{subfigure}
	\hfill
	\begin{subfigure}[b]{0.24\textwidth}
		\centering
		\includegraphics[width=\linewidth]{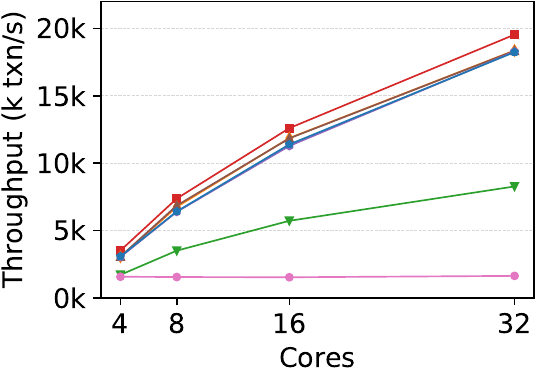}
		\caption{YCSB (R:W = 5:5)}
		\label{fig:ycsb55scaluni}
	\end{subfigure}
	\hfill
	\begin{subfigure}[b]{0.24\textwidth}
		\centering
		\includegraphics[width=\linewidth]{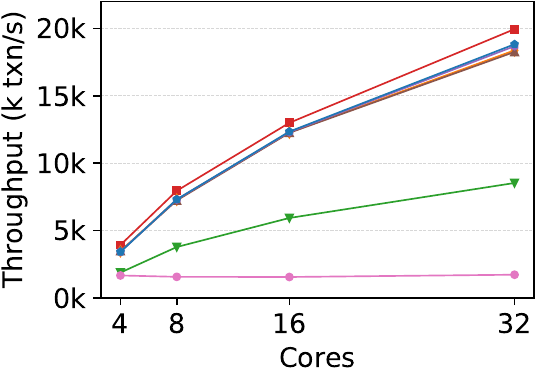}
		\caption{YCSB (R:W = 2:8)}
		\label{fig:ycsb28scaluni}
	\end{subfigure}
	\hfill
	\begin{subfigure}[b]{0.24\textwidth}
		\centering
		\includegraphics[width=\linewidth]{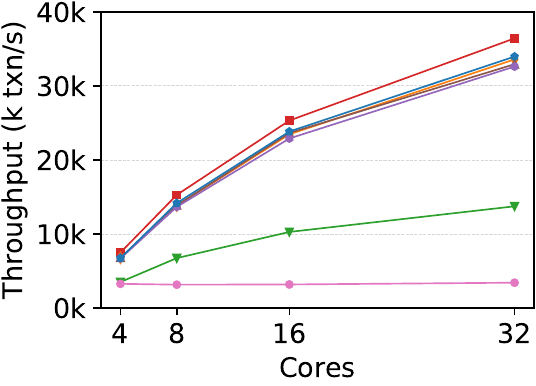}
		\caption{SmallBank}
		\label{fig:SmallBankscal}
	\end{subfigure}
	
	\caption{Throughput scalability with increasing core counts under Uniform distribution}
	\label{fig:scalbilityuniform}
\end{figure*}

\begin{figure*}[t]
	\centering
	
	\includegraphics[width=0.9\textwidth]{figures/legend}
	
	\vspace{2mm}
	
	\begin{subfigure}[b]{0.24\textwidth}
		\centering
		\includegraphics[width=\linewidth]{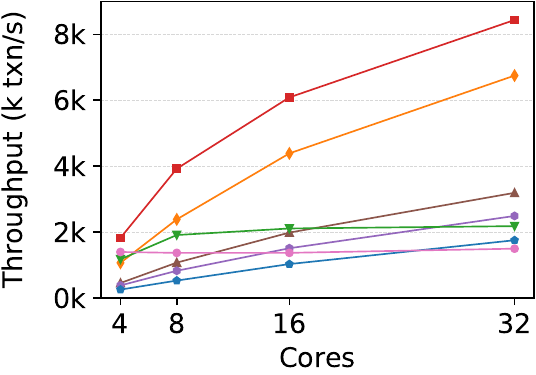}
		\caption{YCSB (R:W = 8:2)}
		\label{fig:ycsb82scalzip}
	\end{subfigure}
	\hfill
	\begin{subfigure}[b]{0.24\textwidth}
		\centering
		\includegraphics[width=\linewidth]{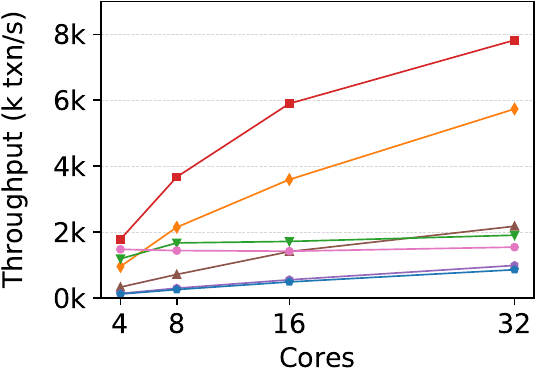}
		\caption{YCSB (R:W = 5:5)}
		\label{fig:ycsb55scalzip}
	\end{subfigure}
	\hfill
	\begin{subfigure}[b]{0.24\textwidth}
		\centering
		\includegraphics[width=\linewidth]{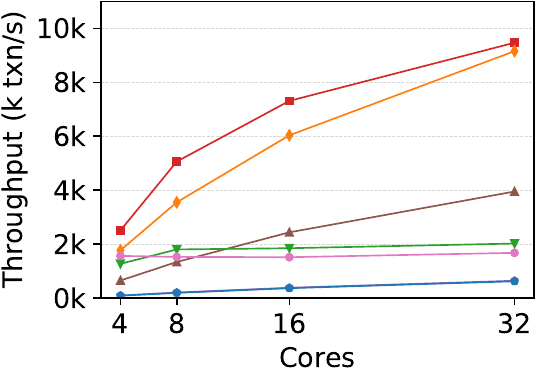}
		\caption{YCSB (R:W = 2:8)}
		\label{fig:ycsb28scalzip}
	\end{subfigure}
	\hfill
	\begin{subfigure}[b]{0.24\textwidth}
		\centering
		\includegraphics[width=\linewidth]{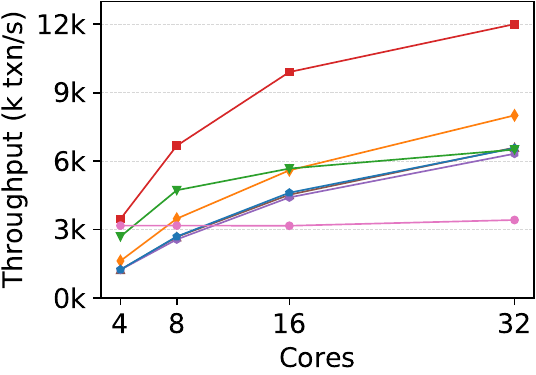}
		\caption{SmallBank}
		\label{fig:SmallBankscalzip}
	\end{subfigure}
	
	\caption{Throughput scalability with increasing core counts under Zipfian distribution (Skew = 0.9)}
	\label{fig:scalbilityzipfian}
\end{figure*}

\begin{figure*}[t]
	\centering
	
	\includegraphics[width=0.9\textwidth]{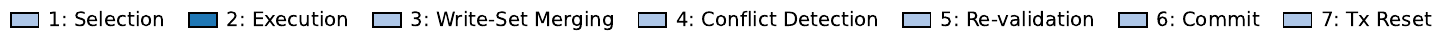}
	
	\vspace{2mm}
	
	\begin{subfigure}[b]{0.24\textwidth}
		\centering
		\includegraphics[width=\linewidth]{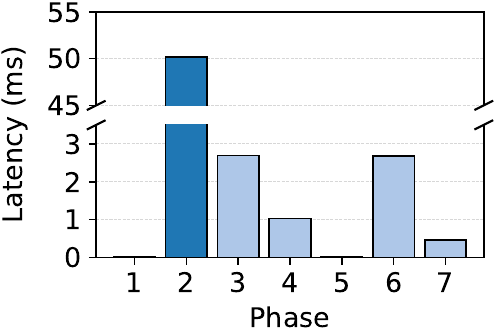}
		\caption{YCSB Uniform}
		\label{fig:pbYCSBuni}
	\end{subfigure}
	\hfill
	\begin{subfigure}[b]{0.24\textwidth}
		\centering
		\includegraphics[width=\linewidth]{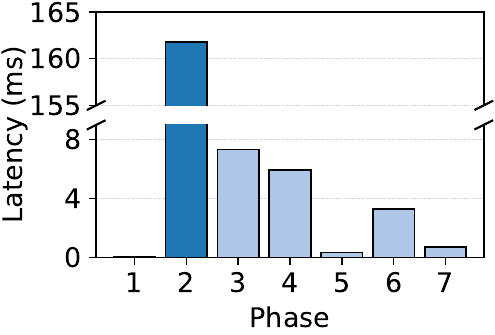}
		\caption{YCSB Zipfian (Skew = 0.9)}
		\label{fig:pbYCSBzip}
	\end{subfigure}
	\hfill
	\begin{subfigure}[b]{0.24\textwidth}
		\centering
		\includegraphics[width=\linewidth]{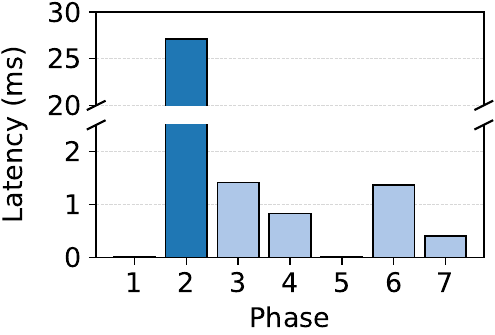}
		\caption{SmallBank Uniform}
		\label{fig:pbSmallBankuni}
	\end{subfigure}
	\hfill
	\begin{subfigure}[b]{0.24\textwidth}
		\centering
		\includegraphics[width=\linewidth]{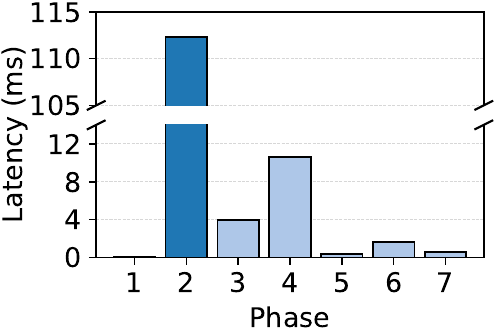}
		\caption{SmallBank Zipfian (Skew = 0.9)}
		\label{fig:pbSmallBankzip}
	\end{subfigure}
	
	\caption{Latency breakdown of different phases in PDCC}
	\label{fig:performancebreakdown}
\end{figure*}

\subsection{Overall Results}
\label{OverallResults}

We evaluate the performance of PDCC w/ Dynamic Batching (extends PDCC with the proposed dynamic batching mechanism), PDCC, PDCC w/o Re-validation (disables the Re-validation mechanism), Aria, Aria w/o Reordering (disables Aria's deterministic reordering method), ChainMaker, and Serial.
For both YCSB and SmallBank, we systematically vary the Zipfian \textit{skew} parameter to simulate different levels of data contention.

Figure~\ref{fig:overall-performance} shows that PDCC w/ Dynamic Batching consistently achieves the highest throughput across all workloads. 
This is because dynamically adapting the batch size to the observed contention allows PDCC to better balance parallelism and contention according to workload characteristics.

\begin{figure*}[t]
	\centering
	
	\includegraphics[width=0.5\textwidth]{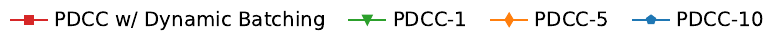}
	
	\vspace{2mm}
	
	\begin{subfigure}[b]{0.24\textwidth}
		\centering
		\includegraphics[width=\linewidth]{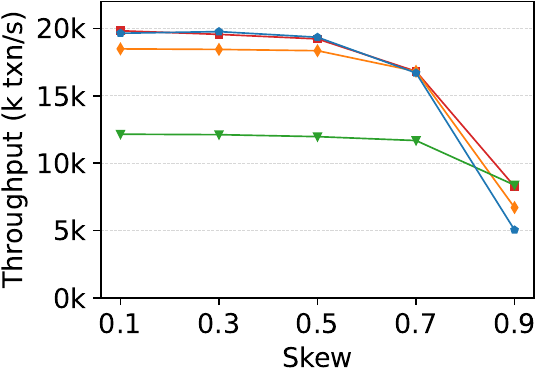}
		\caption{YCSB (R:W = 8:2)}
		\label{fig:ycsb82db}
	\end{subfigure}
	\hfill
	\begin{subfigure}[b]{0.24\textwidth}
		\centering
		\includegraphics[width=\linewidth]{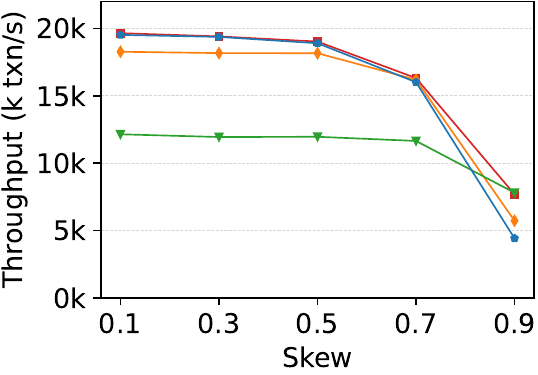}
		\caption{YCSB (R:W = 5:5)}
		\label{fig:ycsb55db}
	\end{subfigure}
	\hfill
	\begin{subfigure}[b]{0.24\textwidth}
		\centering
		\includegraphics[width=\linewidth]{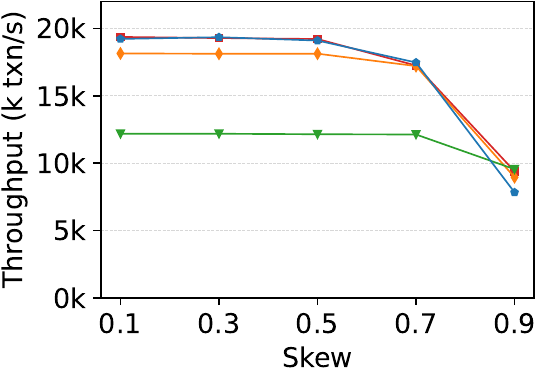}
		\caption{YCSB (R:W = 2:8)}
		\label{fig:ycsb28db}
	\end{subfigure}
	\hfill
	\begin{subfigure}[b]{0.24\textwidth}
		\centering
		\includegraphics[width=\linewidth]{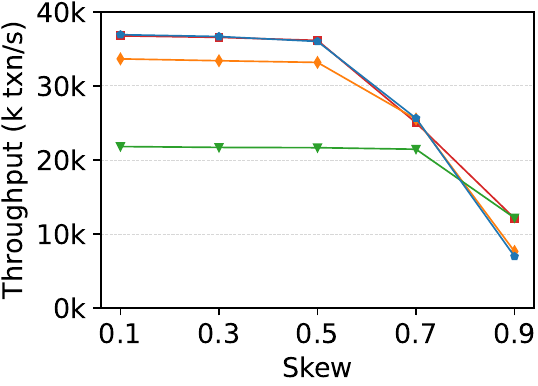}
		\caption{SmallBank}
		\label{fig:SmallBankdb}
	\end{subfigure}
	
	\caption{Effectiveness of dynamic batching against fixed batch size configurations}
	\label{fig:effectivenessofdb}
\end{figure*}

\begin{figure*}[t]
	\centering
	
	\includegraphics[width=0.2\textwidth]{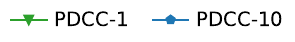}
	
	\vspace{2mm}
	
	\begin{subfigure}[b]{0.24\textwidth}
		\centering
		\includegraphics[width=\linewidth]{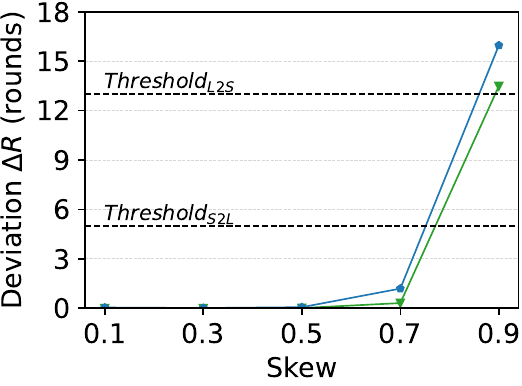}
		\caption{YCSB (R:W = 8:2)}
		\label{fig:ycsb82d}
	\end{subfigure}
	\hfill
	\begin{subfigure}[b]{0.24\textwidth}
		\centering
		\includegraphics[width=\linewidth]{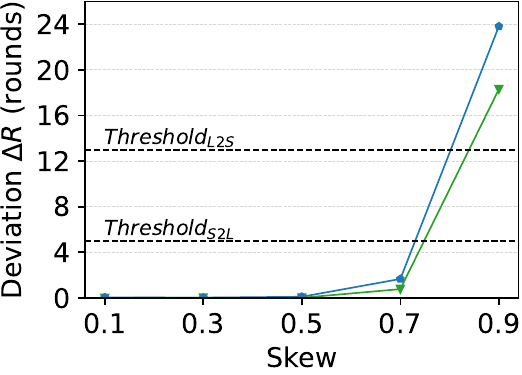}
		\caption{YCSB (R:W = 5:5)}
		\label{fig:ycsb55d}
	\end{subfigure}
	\hfill
	\begin{subfigure}[b]{0.24\textwidth}
		\centering
		\includegraphics[width=\linewidth]{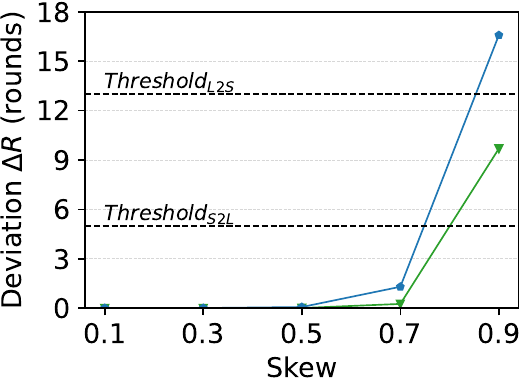}
		\caption{YCSB (R:W = 2:8)}
		\label{fig:ycsb28d}
	\end{subfigure}
	\hfill
	\begin{subfigure}[b]{0.24\textwidth}
		\centering
		\includegraphics[width=\linewidth]{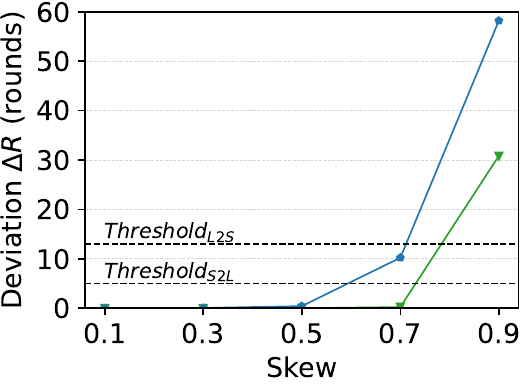}
		\caption{SmallBank}
		\label{fig:SmallBankd}
	\end{subfigure}
	
	\caption{Execution round deviation ($\Delta R$) and switching thresholds of the dynamic batching mechanism}
	\label{fig:deviation}
\end{figure*}

On YCSB, PDCC substantially outperforms PDCC w/o Re-validation under high contention. This is because Re-validation can identify false-aborted transactions and recover additional committable transactions within the same batch. 
Aria's reordering mechanism can also improve throughput by changing the relative order of transactions. 
However, as the write ratio increases, Aria's performance degrades due to its prohibition of WAW conflicts. In particular, when the read/write ratio reaches 2:8, Aria's reordering mechanism provides negligible performance gains.
This is because the WAW prohibition causes excessive aborts under this write-intensive workload, leaving only a small fraction of transactions eligible for reordering and thus limiting the opportunity to identify additional committable transactions.
In contrast, PDCC's Re-validation examines all aborted transactions within the current batch to recover false-aborted transactions, while WAW conflicts are resolved afterward during the Commit phase.
As shown in Figure~\ref{fig:ycsb28}, PDCC outperforms Aria by up to
14.4$\times$ at $\textit{skew}=0.9$.

On SmallBank, a pure read-modify-write (RMW) workload, the throughput curves of PDCC and PDCC w/o Re-validation nearly overlap, as do those of Aria and Aria w/o Reordering. This indicates that neither PDCC's Re-validation nor Aria's Reordering provides significant performance benefits for this workload.
The reason for PDCC's Re-validation is that when multiple transactions $\{\mathit{TX}_0, \mathit{TX}_1, \dots, \mathit{TX}_{n-1}\}$ perform RMW operations on the same account key, each transaction $\mathit{TX}_i$ ($i>0$) has a RAW dependency on all preceding transactions. While $\mathit{TX}_0$ can be safely committed, every subsequent transaction is aborted due to a true conflict with $\mathit{TX}_0$, leaving no false victims for Re-validation to recover.
As for Aria's Reordering, the reason is that under this workload, RAW and WAR dependencies tend to occur together for the same transaction, violating Aria's reordering criterion (which requires transactions not to exhibit both RAW and WAR dependencies simultaneously on preceding transactions).

Compared with ChainMaker, PDCC achieves up to 4.2$\times$ higher throughput under the YCSB workload with $\textit{skew}=0.9$ (Figure~\ref{fig:ycsb28}).
This advantage mainly stems from PDCC's deterministic execution, which enables all nodes to independently execute transactions in parallel while producing an identical serializable result, thereby eliminating the replay stage on replica nodes.

\subsection{Abort Rate}
\label{AbortRate}
To quantitatively evaluate the effectiveness of PDCC's Re-validation and Aria's Reordering, we measure the abort rates before and after applying each mechanism under relatively high contention (\textit{skew} = 0.7 and 0.9). 
Note that, to ensure a fair comparison, PDCC and Aria use the same batch size, set to 5$\times$ the number of CPU cores.

Figure~\ref{fig:abortratio} shows the results. 
On YCSB, PDCC's Re-validation effectively reduces the abort rate across all read/write ratios. 
In contrast, Aria's Reordering reduces the abort rate when the write ratio is low (R:W = 8:2), but its effectiveness diminishes as the write ratio increases, and Aria consistently exhibits a higher abort rate than PDCC.
This is because Aria's WAW prohibition causes excessive aborts, leaving only a small fraction of transactions eligible for reordering and thus limiting the opportunity to identify additional committable transactions.
The high abort rates of Aria under the 5:5 and 2:8 read/write ratios, as shown in Figures~\ref{fig:ycsb55abortratio} and~\ref{fig:ycsb28abortratio}, respectively, explain its poor throughput in Figures~\ref{fig:ycsb55} and~\ref{fig:ycsb28}.
On SmallBank, both PDCC's Re-validation and Aria's Reordering have little effect on the abort rate under this RMW workload, for the reasons discussed in Section~\ref{OverallResults}. 
The nearly unchanged abort rates before and after applying the two mechanisms explain the overlapping throughput curves shown in Figure~\ref{fig:SmallBank}.

\subsection{Scalability}
\label{Scalability}

In this section, we evaluate the scale-up performance by increasing the number of CPU cores and measuring the resulting throughput.
To mitigate the impact of the dual-socket Intel Xeon NUMA architecture on the experimental results, we adopt a balanced CPU configuration. For scalability tests with 4, 8, 16, and 32 cores, we use the \texttt{taskset -c} command to distribute cores evenly across the two NUMA nodes. Additionally, we use \texttt{numactl --interleave=all} to uniformly interleave memory across both NUMA nodes.

Under the Uniform distribution (Figure~\ref{fig:scalbilityuniform}), all methods demonstrate good scalability as the number of CPU cores increases. Under the Zipfian distribution (Figure~\ref{fig:scalbilityzipfian}), PDCC w/ Dynamic Batching and PDCC also exhibit good scalability with increasing CPU cores, whereas Aria scales poorly and substantially lags behind PDCC. In some cases, Aria even underperforms serial execution.

\subsection{Performance Breakdown}
\label{PerformanceBreakdown}

In this section, we analyze the performance breakdown of PDCC on YCSB (R:W = 5:5) and SmallBank. Figure~\ref{fig:performancebreakdown} shows the latency breakdown across the seven phases of PDCC.
Across all workloads, Re-validation (Phase 5) remains exceptionally lightweight. Even under the highly contended YCSB and SmallBank Zipfian workloads, the latency of Re-validation remains at approximately 0.3~ms, accounting for less than 0.3\% of the total processing time.

Under the Uniform distribution, the latency breakdown across different phases exhibits similar trends on YCSB and SmallBank. Taking YCSB as an example, the Execution phase accounts for 90.2\% of the total processing time, while the Commit phase accounts for only 1.8\%. The remaining phases, which collectively constitute the scheduling overhead, account for only 8.0\% of the total time. This demonstrates the lightweight scheduling overhead of PDCC.
Under the Zipfian distribution, higher contention causes more transactions to be aborted and re-executed in subsequent rounds, resulting in an increased number of processing rounds. Consequently, the latency of the Execution phase increases substantially, reaching 161.8~ms on YCSB and 112.3~ms on SmallBank. 

\subsection{Dynamic Batching Effectiveness}
\label{Dynamic Batching Ablation Study}

In this section, we evaluate the effectiveness of the dynamic batching mechanism. 
We first examine the throughput of PDCC with three fixed batch sizes: 1$\times$ (PDCC-1), 5$\times$ (PDCC-5), and 10$\times$ (PDCC-10) the number of CPU cores. 
We then present the throughput of PDCC w/ Dynamic Batching, which adaptively switches between large and small batch sizes to capture the performance benefits under different contention levels.

The results for the three fixed batch sizes in Figure~\ref{fig:effectivenessofdb} indicate that the optimal batch size $B$ is highly contention-dependent. 
Under low contention (\textit{skew} $\le$ 0.5), larger batch sizes perform better, with PDCC-10 achieving the highest throughput. 
As contention increases, the performance gap narrows; at \textit{skew} = 0.7, PDCC-10 and PDCC-5 achieve nearly identical throughput. 
Under extreme contention (\textit{skew} = 0.9), the trend reverses, with PDCC-1 outperforming the larger batch sizes. 
Therefore, no fixed batch size can simultaneously achieve the best performance across different contention levels. 
We thus use 5$\times$ the number of CPU cores as the default batch size when dynamic batching is disabled, as a balanced choice across contention levels.

Dynamic batching eliminates this trade-off by enabling PDCC to use a large batch under low contention and a small batch under high contention. Specifically, we set $B_{\text{large}}$ and $B_{\text{small}}$ to $10\times$ and $1\times$ the number of CPU cores, respectively. As shown in Figure~\ref{fig:deviation}, the round deviation $\Delta R$ of PDCC-10 and PDCC-1 increases with contention and can therefore serve as an indicator of contention intensity. We set $\mathit{Threshold}_{\text{L2S}}=13$ and $\mathit{Threshold}_{\text{S2L}}=5$ to control the switching between the two batch sizes. Starting from the large-batch mode, PDCC switches to the small-batch mode when $\Delta R>13$ and switches back when $\Delta R<5$. The red curve in Figure~\ref{fig:effectivenessofdb} shows that this dynamic batching mechanism effectively combines the performance benefits of PDCC-10 and PDCC-1.

\section{Related Work}
\subsection{Deterministic Concurrency Control}

Deterministic concurrency control protocols can be broadly classified according to whether transaction read-write sets must be known \textit{a priori}. 
Protocols in the first category, such as Calvin \cite{Calvin}, BOHM \cite{BOHM}, PWV \cite{PWV}, Q-Store \cite{QStore}, and Caracal \cite{Caracal}, require transaction access information to be determined before execution. 
Taking Caracal as an example, adapting it to smart contract execution in blockchains presents two fundamental challenges. 
First, runtime-dependent logic in quasi-Turing-complete smart contracts \cite{EthereumYellowPaper} prevents accurate static inference of write sets. 
Second, Caracal's split-on-demand mechanism requires decomposing transactions into fine-grained sub-pieces. Smart contracts compiled into general-purpose bytecode exhibit complex control and data dependencies, making such splitting without expensive program analysis impractical. Furthermore, mapping fine-grained sub-pieces to blockchain VM execution may introduce non-negligible state coordination overhead.
In contrast, PDCC requires no \textit{a priori} knowledge of transaction read-write sets and performs concurrency control at the \emph{transaction level}, making it a more practical fit for blockchain systems characterized by VM-based execution.

The second category comprises protocols that do not require transaction read-write sets to be known \textit{a priori}, including LiTM \cite{LiTM}, DOCC \cite{DOCC}, Aria \cite{aria}, Block-STM \cite{blockstm}, and Spectrum \cite{Spectrum}. 
Block-STM \cite{blockstm} is a representative approach that fixes the serializable order $\pi(T)$ as the input transaction sequence and uses speculative execution to exploit parallelism.
Nevertheless, achieving its high performance relies on VM-assisted execution mechanisms. For example, Block-STM requires the VM to suspend transaction execution upon encountering unresolved read dependencies and resume execution once the dependencies are resolved. 
This capability is currently available in the \emph{Aptos VM} but is absent from most existing VM engines, including the \emph{Diem VM}, \emph{Wasmer}, \emph{EVM}, and \emph{Docker-Go}. 
In contrast, PDCC is a \emph{transaction-level} protocol that is fully VM-agnostic. It performs scheduling based solely on transaction read and write sets, remaining oblivious to the underlying execution environment. 
Therefore, PDCC can be deployed with any VM engine, while its VM-agnostic design also allows multiple heterogeneous VM engines to coexist within a single blockchain system using PDCC as the unified concurrency control protocol.


\subsection{Execution Architecture}
Hyperledger Fabric \cite{fabric} adopts the well-known \emph{Execute-Order-Validate} (EOV) architecture, where endorsement peers execute transaction proposals to generate read-write sets, an ordering service establishes a total order of transactions, and all peers validate the ordered transactions before updating their world states. Several variants have been proposed to optimize Fabric, such as Fabric++ \cite{Fabric++}, Fabric\# \cite{fabric-sharp}, and XOX Fabric \cite{XOXFabric}.
Unlike these works, which focus on system-level optimizations within Fabric's EOV architecture, PDCC targets the fundamentally different \emph{Order-Execute} (OE) architecture \cite{QuorumGighub,FISCO-BCOS,HighthroughputByzantinefaulttolerance}. In this architecture, a globally consistent transaction sequence is established first, after which all nodes independently execute transactions using PDCC without further inter-node coordination, deterministically reaching identical serializable states.

\section{Conclusion}

We presented PDCC, a deterministic concurrency control protocol that operates without \textit{a priori} knowledge of transaction read-write sets. By incorporating RAW-based conflict detection, lightweight re-validation, WAW conflict resolution, and dynamic batching, PDCC reduces unnecessary aborts while preserving serializability and determinism.
Experiments on YCSB and SmallBank demonstrate that PDCC outperforms Aria by up to 14.4$\times$ and the ChainMaker execution layer by up to 4.2$\times$ in throughput, demonstrating its practicality for high-performance transaction processing systems.

\begin{acks}
	We thank the Beijing Academy of Blockchain and Edge Computing for its support of this work.
\end{acks}

\bibliographystyle{ACM-Reference-Format}
\bibliography{ref}

\end{document}